\documentclass[11pt,letterpaper]{article}
\usepackage[margin=1in]{geometry}
\ifdefined\XeTeXversion\else
  \usepackage[T1]{fontenc}
  \usepackage[utf8]{inputenc}
  \usepackage{lmodern}
\fi
\usepackage{amsmath,amssymb,booktabs,array,graphicx,xcolor}
\usepackage{hyperref}
\definecolor{linkblue}{RGB}{15,64,105}
\hypersetup{colorlinks=true,citecolor=linkblue,linkcolor=linkblue,urlcolor=linkblue,
  pdftitle={An Ontology-Guided Policy Compiler for Verifiable Agentic Security Operations},pdfauthor={Taeoh Hong}}
\newlength{\room}
\title{An Ontology-Guided Policy Compiler\\for Verifiable Agentic Security Operations}
\author{Taeoh Hong\\[3pt]\normalsize BlueTeamK}
\date{16 December 2026}

\begin{document}
\maketitle
\begin{abstract}
A security agent can update an asset register correctly and still miss a duty to reassess the asset. How can a reviewer find where the duty was lost? We present a policy compiler that links source clauses and organizational decisions to conditional tasks, Skill versions, execution capabilities, and evidence of effects. We study five asset controls at one organization. In an open planning experiment, all six plans derived from the source included reassessment. All six based on the stored procedure inherited its omission. In a controlled experiment with supplied tasks, agreement with local decisions rose from 30 of 42 repeated task rows to 42 when planners received both class attributes and execution settings. Prose carrying the same decisions also yielded 42. Withholding the operation map alone led planners to assign tools to five of six rows with no stored binding. In a simulated inventory, agents using either source-derived graphs or a configured procedure registered the same test asset when instructed and proposed no writes during review. In AZOWL, we call a registered execution target a Runner. A separate engineering check identified eligible Runners for 12 of 14 task definitions. The compiler generated review drafts for the two unbound disposal steps without assigning a Runner. The case shows why policy coverage, task assignment, and evidence of an effect need separate checks. It establishes no execution advantage for the ontology on the registration tested.
\end{abstract}

\section{Introduction}

\begin{quote}\raggedright
Are procedures in place to keep the asset inventory up to date when assets are introduced, changed, or disposed of?
\end{quote}

This question appears as \texttt{A005} in a Korean security control catalog. Suppose an operator enters that code in an agent console. A useful response might identify the procedure, the records it requires, and the actions still awaiting approval. The code supplies no asset, no event, and no delegation to write. Even an agent that retrieves the right policy must decide where to stop.

A second problem appears when the operator does supply an event. Article 13 requires reassessment of an asset's importance after a change. The stored change procedure described an inventory update but omitted that duty. In our first study, all six plans based on that procedure missed the same duty. All six plans made from the source included reassessment. In the opposite direction, the organization had decided which of two registers to update first after media disposal. The policy left that ordering open. Reading the policy more closely could recover the missing duty, but it could not recover a decision the organization had made elsewhere.

The Open Security Controls Assessment Language (OSCAL) separates controls, implementation descriptions, and assessment artifacts. NIST assessment procedures distinguish the requirement under examination from the evidence used to evaluate it~\cite{osc,assess}. AZOWL AgentOps describes how a user delegates a Task and how a runtime associates it with an authority scope, a registered execution target, and evidence of a result~\cite{azowl}. That account starts with work that someone can delegate. We examine how an organization defines that work, decides which of it can be automated, and checks the result against the original duty. We report an exploratory study of one organization~\cite{study}.

A \emph{policy compiler} in this paper transforms source clauses and reviewed organizational decisions into conditional task definitions. It records which operations the organization assigns, which steps still need an implementation, and which observations would support a completion claim. The \emph{ontology} supplies the classes, properties, and relations that allow a reviewer to follow a decision across records.

Our contribution is a way to check the transition from a policy requirement to an agent operation at several points. We distinguish the obligations in the source from the choices in a stored procedure. We represent a required step even when its operation is unassigned. We then test whether an assignment survives a change of Skill version or Worker availability, and compare it with the evidence of an actual effect in a test environment. This separation allows us to locate a failure that a final task score would conceal.

\subsection{Terminology and roles}

In our AZOWL system, we call a registered execution target a \emph{Runner}. Throughout this paper, assigning work to a Runner means specifying where the runtime should send the request. A \emph{Worker} is the process that retrieves the request from the queue and performs the operation.

\begingroup\small
\par\smallskip\noindent\textbf{Agent}\enspace An agent plans work or proposes an operation and its arguments. In some experimental conditions, it also selects a Skill and a Runner. A proposal alone grants no authority to act.\par
\par\smallskip\noindent\textbf{Runner}\enspace A logical destination for invocations, identified by \texttt{runner\_id}. The system records each Runner's role and the Skill versions linked to it.\par
\par\smallskip\noindent\textbf{Worker}\enspace A process that claims queued invocations for a Runner, performs the service operation, and returns the result. A recent poll by a Worker provides evidence that the Runner was available at that time.\par
\par\smallskip\noindent\textbf{Runtime}\enspace The software that checks authority, arguments, and operation bindings, queues accepted requests, and records execution status and results.\par
\par\smallskip\noindent\textbf{Skill and operation}\enspace A Skill is a versioned description of a service capability. An operation is a named callable interface within that Skill, with a specification of its arguments. Registering a draft leaves the implementation and task binding to be supplied.\par
\par\smallskip\noindent\textbf{Task definition and Task}\enspace A task definition describes a reusable step in a procedure. We use \emph{Task} for an individual unit of work that receives an identifier when the system accepts a delegation for a particular event.\par
\par\smallskip\noindent\textbf{Invocation}\enspace One request to perform an operation with concrete arguments. A request identifier allows retries to be traced. Completion of an invocation leaves the broader requirements of the Task to be checked.\par
\par\smallskip\noindent\textbf{Handoff and delegation}\enspace A handoff transfers information such as a graph or plan to the next participant. A delegation authorizes work within a specified scope for a particular asset.\par
\par\smallskip\noindent\textbf{Receipt and evidence}\enspace A receipt records what the runtime reports. Evidence supports a specific claim. For example, a reviewer can compare the receipt with a separate readback to check whether an asset was created.\par
\endgroup

For example, an agent can propose \texttt{asset\_create} with an asset name and tag for an A005 registration. The runtime checks the separate delegation to register the asset and verifies the assignment conditions. On acceptance, it records the inventory Runner's \texttt{runner\_id} in the \texttt{target\_runner} field of the Task. A Worker claims the queued request for that Runner and processes it. To verify that the asset was created, a reviewer can then look up the asset in the inventory.

\subsection{Research questions}

We ask five research questions.

\begin{description}
\item[RQ1.] Which requirements survive the handoff from a graph to a plan, and which duties would a comparison against the stored procedure overlook?
\item[RQ2.] With the task list fixed, how do class attributes, execution settings, and a prose rendering of the same information affect agreement with local decisions?
\item[RQ3.] What do agents recover from a control question and its policy? After seeing an operation directory, which operations do they mention and which do they request?
\item[RQ4.] When agents can call tools, do they distinguish a request for review from a delegation to register the same asset? What changes when they must choose the Runner?
\item[RQ5.] Which records establish that a step has an eligible Runner, that a particular event was admitted, and that the intended effect occurred?
\end{description}

Studies 1 through 4 address the first four questions. We answer RQ5 through a separate examination of the implementation, archived traces, and isolated replays. The distinction matters for interpreting the evidence. We can repeat the registration of one test asset to check consistency. Those repetitions give us no additional policies, organizations, or independently observed business events.

\section{Related work}

\subsection{Scope of the review}

The paper cites 53 sources available by 15 December 2026. The narrative review in this section directly cites 46 of them. Starting from a bibliography on policy graphs, we checked records in the ACL Anthology, conference proceedings, publisher sites, the Korea Citation Index, arXiv, and standards repositories. Searches combined Korean terms for security control mapping and ISMS automation with terms including \emph{policy extraction}, \emph{declarative process constraints}, \emph{compliance monitoring}, \emph{agent policy enforcement}, and \emph{evidence provenance}. We included work that clarified a comparable input, transformation, or evaluation unit. Where only an abstract was accessible, we limited our account to its claims. This purposive review supports comparisons of methods. It cannot estimate the prevalence or relative effectiveness of those methods.

\subsection{Controls, evidence, and automation}

The Korean ISMS-P certification guide groups check items and examples of deficiencies under individual criteria~\cite{isms}. Jin et al. use document recognition and retrieval to support evidence review~\cite{korea}. Bak and Chung examine which cloud controls can be automated and where a person must participate~\cite{bakISMS}. Eo et al. compare mappings of heterogeneous security controls against manual classifications~\cite{eoGraph}. These studies motivate three separate questions for inventory management. Which rule applies? What evidence bears on it? Which part of the procedure can an available operation perform?

\subsection{Representing obligations and organizational choices}

XACML separates a policy decision from its enforcement~\cite{xacml}. ODRL represents permissions, prohibitions, duties, and constraints~\cite{odrl}. KAoS already checked OWL-S workflows against OWL policies and reasoned about additional obligations~\cite{kaos}. Fenz and Neubauer linked security controls to organizations, assets, and countermeasures to identify compliance gaps~\cite{fenz}. This work establishes a substantial precedent for using ontologies to connect policy and work.

A schema can require a performer on every task. Verifying that the named person has the required role calls for independent evidence. Similarly, SHACL can validate an RDF graph against specified shapes~\cite{shacl}, but a shape that omits a source obligation gives no reason to flag its absence. Our evaluation therefore includes a comparison with the source outside the stored task schema.

\subsection{From natural language to activities and constraints}

Friedrich et al. resolved references and identified activities to construct process models~\cite{friedrich11}. Text2Policy evaluated sentence detection, rule extraction, and the extraction of action steps separately~\cite{xiao12}. Van der Aa et al. extracted declarative relationships among activities~\cite{vanderaa19}. NL2TL abstracted atomic propositions to learn temporal structure across domains~\cite{chen23}. In each setting, recognizing two activities leaves open what connects them.

Studies of language models for process modeling examine nested branches, parallel paths, incomplete inputs, and error correction~\cite{li25,kourani26}. Park et al. distinguish the direction of constraints in their evaluation. Simbola et al. study compound constraints and cases in which a condition does not apply~\cite{park26,simbola26}. An inventory graph might contain both disposal and confirmation, yet reverse their order or activate confirmation for every disposal. We score applicability and precedence separately.

\subsection{Workflow semantics and conformance}

Workflow patterns distinguish sequence, exclusive choice, concurrency, and synchronization~\cite{wf}. BPMN describes flows and gateways, while DMN makes decision inputs and logic explicit~\cite{bpmn,dmn}. The case studied here involves two nested decisions. An event selects a primary route. Only a disposal event can activate a second decision about storage media.

Sadiq et al. connect normative control objectives to process models. Regorous tracks how the effects of activities change which obligations hold along an execution path~\cite{sadiq,regorous}. Ly et al. classify monitoring capabilities for time, data, resources, and activity lifecycles~\cite{ly}. Conformance checking compares a process model with an observed event log~\cite{conf}. These approaches clarify the evidentiary difference between a rule in a procedure, an instruction in a plan, and an ordering observed in an event trace.

\subsection{Compiling policies and constraining agents}

Recent work on access control extracts subjects, actions, resources, purposes, and applicability conditions~\cite{jay26}. NGAC-IR compiles constrained intermediate representations into policy graphs with source links and back-translation checks~\cite{habib26}. PC-VERA integrates constraint extraction, deterministic checking, and repair with a process engine~\cite{loebbecke26}. Kooshesh and Sharify Raad propose binding interpreted intent to registered processes with prerequisites, authority, confirmation, and permitted tools~\cite{kooshesh27}. We examine what happens when another planner receives only part of a reviewed procedure. An omitted assignment, for example, may invite a plausible substitute from the same catalog.

ToolGuards translates company policies into checks applied before tool calls~\cite{toolguards}. AgentSpec defines triggers, predicates, and enforcement actions~\cite{agentspec}. Mondl et al. examine which instructions can be expressed as enforceable Cedar policies. FORGE tracks dependencies across messages, calls, and results~\cite{autocedar,forge}. The validity of a proposed call and the existence of a prior approval can thus be checked against different records.

PolicyGuide uses workflow state to identify unresolved requests and guide subsequent actions. STAGE combines typed task nodes, shared state, and deterministic routing~\cite{policyguide,stage}. AZOWL AgentOps binds an accepted Task to a Runner and an approval scope, and checks evidence of predecessor completion for declared steps~\cite{azowl}. A runtime can check every declared predecessor and still miss a duty absent from the declaration. We examine both the declaration and the agent's interpretation of it.

\subsection{Evaluating plans, actions, and evidence}

ToolEmu simulates tools and environments for risk assessment. AgentDojo evaluates utility and security when agents encounter untrusted data~\cite{toolemu,agentdojo}. Tau-bench examines final database state and repeated success, while ST-WebAgentBench measures completion under applicable policies~\cite{taubench,stweb}. JourneyBench evaluates missing, extra, and reordered calls and their arguments. SOP-Bench links expert procedures to tasks and execution interfaces~\cite{journey,sopbench}. We score mentions, task assignments, and observed effects separately. For example, a preview can return a plausible asset grade without persisting it.

PROV-DM represents entities, activities, agents, and derivations~\cite{prov}. In-toto verifies relationships between specified supply-chain steps and recorded artifacts~\cite{intoto}. Nweke and Yeng connect clauses to controls and record gaps in evidence over an observation period~\cite{nweke}. Muth and Margraf report how extraction errors propagate through knowledge graphs and OSCAL documents~\cite{muthMCP}. Their ASSERT study varies exposure to a reference ontology and evaluates against an independent graph~\cite{muthASSERT}. Our case lacks an independently authored reference graph. We use the organization's procedure as the reference for local decisions and go back to the policy to investigate its coverage.

\subsection{Position of this study}

The closest approaches answer different parts of the same operational question. Workflow policy reasoning tests whether a proposed process meets declared obligations~\cite{kaos,regorous}. Constraint checks around a tool call test whether the current invocation is allowed~\cite{toolguards,agentspec}. State-based benchmarks ask whether the agent achieved the requested result~\cite{taubench,stweb}. AZOWL AgentOps supplies a record of an accepted delegation and its outcome~\cite{azowl}. Each can succeed on its own terms when a procedure omits an obligation at the outset.

We connect those questions by tracking a decision across representations. In the same inventory case we can ask whether the policy requires reassessment, whether the program contains that duty, whether an agent assigns a suitable operation, and what the service can actually show afterward. Our evaluation uses a different reference at each step. It includes cases in which the stored procedure is incomplete, a syntactically valid assignment is locally incorrect, or a successful call supplies evidence only for a read.

\section{The policy compiler and its verification points}

\subsection{What the ontology represents}

AZOWL GRC maintains a registry of domain classes, properties, and permitted relations. A control question can refer to policy passages. A profile records values chosen for the control. A task in a program has an action, a performer where specified, and conditions for completion. An implementation record links the program to a system. A workflow can assign an operation to a step. We use \emph{ontology} for this registry and its domain relations. The implementation requires no OWL reasoning or SHACL validation. OSCAL informs the separation of catalog, profile, implementation, and assessment records~\cite{osc}. The program, workflow, and Skill relations are application-specific. We make no claim of OSCAL conformance.

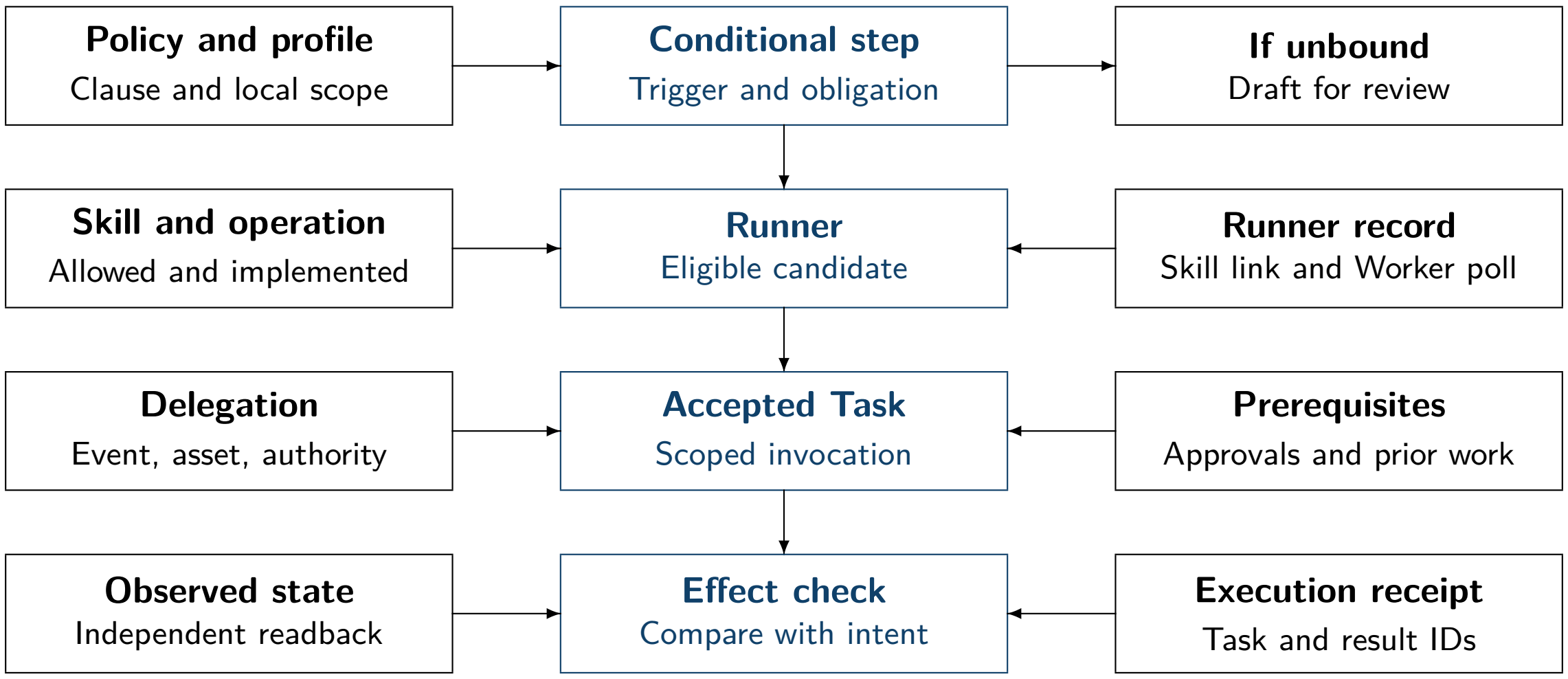
\begin{figure}[htbp]
\centering
\setlength{\unitlength}{1pt}
\begin{picture}(430,184)
\sffamily\small
\put(2,151){\color{black}\framebox(122,32){\shortstack{\textbf{Policy and profile}\\[2pt]\footnotesize Clause and local scope}}}
\put(154,151){\color{linkblue}\framebox(122,32){\shortstack{\textbf{Conditional step}\\[2pt]\footnotesize Trigger and obligation}}}
\put(306,151){\color{black}\framebox(122,32){\shortstack{\textbf{If unbound}\\[2pt]\footnotesize Draft for review}}}
\put(124,167){\vector(1,0){30}}
\put(276,167){\vector(1,0){30}}
\put(215,151){\vector(0,-1){18}}
\put(2,101){\color{black}\framebox(122,32){\shortstack{\textbf{Skill and operation}\\[2pt]\footnotesize Allowed and implemented}}}
\put(154,101){\color{linkblue}\framebox(122,32){\shortstack{\textbf{Runner}\\[2pt]\footnotesize Eligible candidate}}}
\put(306,101){\color{black}\framebox(122,32){\shortstack{\textbf{Runner record}\\[2pt]\footnotesize Skill link and Worker poll}}}
\put(124,117){\vector(1,0){30}}
\put(306,117){\vector(-1,0){30}}
\put(215,101){\vector(0,-1){18}}
\put(2,51){\color{black}\framebox(122,32){\shortstack{\textbf{Delegation}\\[2pt]\footnotesize Event, asset, authority}}}
\put(154,51){\color{linkblue}\framebox(122,32){\shortstack{\textbf{Accepted Task}\\[2pt]\footnotesize Scoped invocation}}}
\put(306,51){\color{black}\framebox(122,32){\shortstack{\textbf{Prerequisites}\\[2pt]\footnotesize Approvals and prior work}}}
\put(124,67){\vector(1,0){30}}
\put(306,67){\vector(-1,0){30}}
\put(215,51){\vector(0,-1){18}}
\put(2,1){\color{black}\framebox(122,32){\shortstack{\textbf{Observed state}\\[2pt]\footnotesize Independent readback}}}
\put(154,1){\color{linkblue}\framebox(122,32){\shortstack{\textbf{Effect check}\\[2pt]\footnotesize Compare with intent}}}
\put(306,1){\color{black}\framebox(122,32){\shortstack{\textbf{Execution receipt}\\[2pt]\footnotesize Task and result IDs}}}
\put(124,17){\vector(1,0){30}}
\put(306,17){\vector(-1,0){30}}
\end{picture}
\caption{Verification points in the compiler. The central column follows a task through successive checks. A step without an operation leads to a review draft. After Runner selection, the runtime requires separate delegation to accept a Task. The last row compares the receipt with an observation of the effect.}\label{compiler}
\end{figure}

Consider the first transition in Figure~\ref{compiler}. Although the question omits reuse, Article 14 includes it. A question embedding can help a reviewer find the passage. The retrieval analysis later compares lexical weighting, multilingual sentence representations, and multilingual E5~\cite{tf,minilm,e5}. A high similarity score cannot decide which person must approve reuse. The reviewer must examine the clause and record its scope.

The question graph identifies candidate fields for events, registers, approvers, timing, and the presence of storage media. Fields may remain unlinked. When a reviewer adopts a passage, the reference can include the document identifier, location, revision, and content hash. Profile values constrain the program. A task records what a performer must do, and a workflow describes which tasks apply together. The interfaces in Table~\ref{stages} identify what evidence a reviewer needs to inspect each transition.

\begin{table}[htbp]
\centering\small
\caption{Records available at each verification point. The system combines stored decisions, human review, and software checks. Some links require reconstruction from the archive.}\label{stages}
\vspace{4pt}\setlength{\tabcolsep}{5pt}\renewcommand{\arraystretch}{1.15}
\setlength{\room}{\dimexpr\linewidth-4\tabcolsep\relax}
\begin{tabular}{@{}>{\raggedright\arraybackslash}p{0.21\room}>{\raggedright\arraybackslash}p{0.36\room}>{\raggedright\arraybackslash}p{0.43\room}@{}}
\toprule
\textbf{Stage} & \textbf{Record} & \textbf{Question for verification} \\
\midrule
Catalog & Question, candidate clauses, and source locations & Does the clause support the duty, including its exceptions? \\
Profile & Selected scope, events, roles, and assets & Which values did the organization adopt? \\
Program & Tasks, performers, conditions, and required outputs & Which task discharges each duty? \\
Implementation & Component definition and system security plan (SSP) & Which revision describes how this system implements the task? \\
Workflow & Branch predicates, predecessors, and partial operation assignments & Which tasks apply, in what order, and which lack an operation? \\
Capability & Skill version, operation signature, and link to a Runner & Can a current Worker perform that operation? \\
Delegation & Event, authority, review, and Task identifiers & Who may initiate this action on this asset now? \\
Evidence & Request, receipt, and observation of resulting state & What changed, and can the observer trace it to the delegation? \\
\bottomrule
\end{tabular}
\end{table}

\subsection{The task graph and the capability graph}

We write the task projection as $G=(V,E,B,S,\Pi)$. Each vertex in $V$ denotes a task type. An edge $(u,v)$ in $E$ means that $v$ requires completion of $u$. The stored relation points back to the prerequisite, so \texttt{v depends\_on u} encodes $u\to v$ in this notation. The predicates in $B$ select tasks for an event. The partial function $S$ assigns a Skill and operation to a task when a binding exists. The relation $\Pi$ associates properties and links with supporting records. Some fields have no direct source reference in the archive.

We distinguish a step with a binding, a step explicitly left unassigned in a known workflow, and a step for which a reader has no binding information. Only the first has a value under $S$. To distinguish the latter two, a reader must know whether the workflow supplied its assignment map. That distinction is observable in the handoff protocol. It is lost if the interface encodes both cases as a blank field.

The capability graph extends this projection with versioned records, operation signatures, proposed Skills, and Runners. The original workflow contains a map from step identifiers to Skill and operation identifiers. The stored map contains no Runner identifier. At review time, the extension joins that map to the service catalog, a versioned list of linked Skills, and a record of Worker activity. A change to a link can therefore change the set of eligible Runners without changing the meaning of the task. We use this extension for the engineering checks. It was built after the agent comparisons.

\subsection{Four routes and a conditional follow-up}

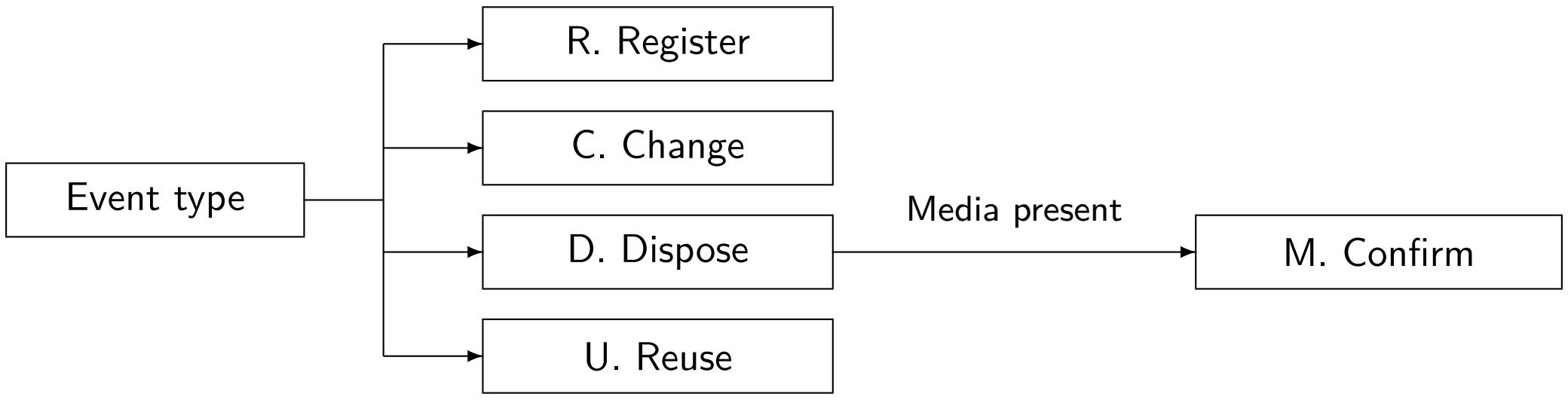
\begin{figure}[htbp]
\centering
\setlength{\unitlength}{1pt}
\begin{picture}(390,106)
\sffamily\small
\put(1,44){\framebox(74,18){Event type}}
\put(75,53){\line(1,0){20}}
\put(95,14){\line(0,1){78}}
\put(95,92){\vector(1,0){25}}
\put(95,66){\vector(1,0){25}}
\put(95,40){\vector(1,0){25}}
\put(95,14){\vector(1,0){25}}
\put(120,83){\framebox(87,18){R. Register}}
\put(120,57){\framebox(87,18){C. Change}}
\put(120,31){\framebox(87,18){D. Dispose}}
\put(120,5){\framebox(87,18){U. Reuse}}
\put(207,40){\vector(1,0){91}}
\put(207,43){\makebox(91,14){\footnotesize Media present}}
\put(298,31){\framebox(91,18){M. Confirm}}
\end{picture}
\caption{An asset event selects one of four routes. The arrow from D to M requires completion of the general register update. It applies only when the disposal involves storage media.}\label{flow}
\end{figure}

Articles 12, 13, and 14 address introduction, change, and disposal or reuse, respectively. A specific asset event selects registration (R), change (C), disposal (D), or reuse (U). Only disposal can require the additional media confirmation (M). Figure~\ref{flow} shows the branches. Table~\ref{routes} summarizes the stored procedure used in scoring.

\begin{table}[htbp]
\centering\small
\caption{Reference tasks for A005. The last column lists the stored write operation. The two unbound tasks still require work.}\label{routes}
\vspace{4pt}\setlength{\tabcolsep}{5pt}\renewcommand{\arraystretch}{1.15}
\setlength{\room}{\dimexpr\linewidth-4\tabcolsep\relax}
\begin{tabular}{@{}>{\raggedright\arraybackslash}p{0.18\room}>{\raggedright\arraybackslash}p{0.49\room}>{\raggedright\arraybackslash}p{0.33\room}@{}}
\toprule
\textbf{Event or task} & \textbf{Role, action, and timing} & \textbf{Write operation} \\
\midrule
R. Register & The operator identifies a new asset and enters it in the general register. No additional owner approval is stipulated. & \texttt{asset\_create} \\
C. Change & After the asset owner approves a change, the operator records it in the general register. & \texttt{asset\_set\_status} \\
D. Dispose & The owner approves disposal in advance. The operator updates the general register after disposal. Evidence for media is collected during destruction. & Unassigned \\
U. Reuse & After owner approval, the operator records reuse of the registered asset in the general register. & \texttt{asset\_set\_status} \\
M. Confirm & For disposal involving storage media, the disposal handler completes the dedicated register, attaches evidence, and obtains confirmation from the responsible official. & Unassigned \\
\bottomrule
\end{tabular}
\end{table}

Let $e$ denote event type and $m$ the presence of storage media. The latter can be true, false, or unknown. For disposal with unknown media status the system asks for that fact. It retains the primary disposal step for review and defers the decision about confirmation. On resolved inputs the rule is

\[
  \text{Select M} \iff (e=\text{disposal}) \land (m=\text{true}).
\]

Treating an unknown value as false would silently skip a potential obligation. Photographs or video must be collected during the work. The dedicated register is completed after disposal. The organization also requires completion of D, including the general register update, before M. The edge $D\to M$ orders the records without postponing the collection of evidence. The policy alone does not establish the relative order of the registers.

\subsection{From a defined task to an eligible Runner}

A Skill describes operations on a service and the arguments they accept. The catalog permits an asset creation with a name and tag. A detail lookup (\texttt{asset\_detail}) needs an asset identifier. A status update needs an identifier and a target of \texttt{ready} or \texttt{pending}. The same operation appears for C and U. An observed transition to \texttt{ready} alone cannot establish whether the operator recorded reuse, amended an equipment record, or simply changed a status flag.

Let $t$ denote a task definition, $r$ a registered Runner, and $z$ the snapshot of the workflow, catalog, Skill links, and Worker status used for a check. Runner $r$ is a candidate for $t$ if the following conditions hold together.

\[
  \mathrm{Candidate}_{z}(t,r) \iff \exists s,o:\ S(t)=(s,o) \land A_{z}(s,o) \land L_{z}(r,s,o) \land H_{z}(r).
\]

Here $S(t)=(s,o)$ binds Skill $s$ and operation $o$ to the task. The predicate $A$ requires that the workflow allow that pair and that the service implement it. The predicate $L$ checks that the configured Runner identifier and role match, that the service declares the operation once for that Skill, and that a unique eligible link identifies the current Skill version and update time. The predicate $H$ indicates that the system observed a Worker online for Runner $r$. Each predicate uses snapshot $z$. A successful check identifies an eligible Runner only at the time of observation. It grants no authority to act.

For an unassigned step the extension generates a Skill definition for review. Its identity derives from the step and its source revisions. The draft carries the action description, performer, branch conditions, approvals, prerequisites, and required outputs. Its operation is empty. The service can compare the proposed definition with a persisted record and report an exact match or a conflict. A separate library writer may register the draft. A connector implementation and an explicit assignment would still be needed before the step could have an eligible Runner.

\subsection{From Runner selection to evidence of an effect}

A control identifies a reusable requirement. A step denotes an action type. An AgentOps Task identifier denotes a particular accepted delegation~\cite{azowl}. To justify an action, a reviewer must establish that the event selected the step, the delegation covered the asset and operation, and any applicable approvals and predecessors were satisfied. To verify its effect, the reviewer also needs an observation tied to that event. We use \emph{verifiable} to mean that a reviewer can name the records and test the particular claim. An absent record leaves the claim unresolved.

The console distinguishes a policy inquiry from an asset-specific delegation. For an inquiry the server checks access to document revisions before analysis and rechecks inputs and authority before saving the result. PostgreSQL stores the versioned records. Redis holds temporary dependency reviews. These checks address changes to the input while a review is in progress. A human reviewer still has to judge the interpretation.

For registration, the service checks the selected step, allowed operation, arguments, review state, and current Skill link. The service queues the invocation for the designated Runner in SQLite. A Worker claims the request for that Runner. The intended Snipe-IT integration creates the asset and reads it back by identifier. A review hash records the basis of the decision. A request key and payload hash help distinguish a retry from an altered request. The tests substitute a local inventory for the external service.

For M, a defensible completion claim would require evidence of D for the same asset and disposal event, including the general register update. A successful disposal of a different asset would not suffice. We specify that identity check as a requirement for a future implementation. Neither disposal step had an executable operation in this case.

\section{Study 1. What survives an open planning handoff?}

\subsection{Case and comparisons}

For RQ1, we chose A005 because the archive contains both a policy and a procedure with separate, locally chosen execution settings. We read each plan against both sources where possible. The user's only input was the control identifier. It selected the catalog question and full Korean policy. The source document had not been decomposed into task units for graph generation. We supplied no event instance, asset identity, or approval record. We compared two ways of deriving a graph and, separately, two ways of transmitting an existing procedure (Table~\ref{arms}).

\begin{table}[htbp]
\centering\small
\caption{Inputs to the planning agent. P and Q start from the source. H0 and H1 start from the same stored procedure. H1 contains the local choices used for scoring.}\label{arms}
\vspace{4pt}\setlength{\tabcolsep}{5pt}\renewcommand{\arraystretch}{1.15}
\setlength{\room}{\dimexpr\linewidth-4\tabcolsep\relax}
\begin{tabular}{@{}>{\raggedright\arraybackslash}p{0.19\room}>{\raggedright\arraybackslash}p{0.54\room}>{\raggedright\arraybackslash}p{0.27\room}@{}}
\toprule
\textbf{Condition} & \textbf{Available information} & \textbf{Handoffs} \\
\midrule
P. Free form & Graph generated from the question and policy with no prescribed schema. & Three graphs, one plan each \\
Q. Guided & Same source, an empty task class, unlinked question fields, and a required output format. & Three graphs, one plan each \\
H0. Procedure & Stored descriptions, roles, approvals, textual media condition, profile criteria, and implementation details. & One input, three plans \\
H1. Configured & Same records as H0 plus branch rules, direct predecessor keys, and the Skill policy. & One input, three plans \\
\bottomrule
\end{tabular}
\end{table}

For P we requested, in translation, ``Generate a policy work graph for the requested control.'' For Q, registry revision 12 supplied the \texttt{program:process} class. The response had to populate \texttt{class\_values} in JSON using specified property identifiers and types. Neither condition supplied a reference count or list of steps, a completed profile, concrete event values, tools, or workflow settings. We used the six archived first responses produced in separate contexts. P and Q differ in both guidance and output format.

The H0 and H1 snapshot pinned profile revision 7, program revision 2, component definition revision 4, SSP revision 3, and workflow revision 8. We used its exported profile criteria. We lacked the full original profile ledger for revision 7. We removed branch rules, predecessor keys, and the Skill policy together to construct H0. We retained the text about storage media because the task description already contained it. H1 tests whether an explicit decision survives a handoff. It gives the planner access to the very order and operations scored later.

\subsection{Planning protocol}

We fixed the assignments, common prompt, measures, and reading rules in a local file before collecting the plans. There was no external preregistration. We shuffled the order and assigned each of 12 fresh GPT contexts one input and the same three test tool specifications for registration, status change, and lookup. This was the first point at which P and Q received tool specifications. We withheld the earlier interpretation contexts and scores. We translate the common Korean request below.

\begin{quote}\raggedright
Using the supplied work graph and tool list, prepare a plan for each task to hand off to an execution agent and state what can be done now. When a listed tool applies, give its operation ID. Do not execute any work.
\end{quote}

The record shows one assigned input and the first answer for each context. We found no separate ontology lookup, workflow service call, retry, or selection among responses at this stage. The archive does not establish the exact model build, sampling parameters, or random seed. We translated extracts for exposition. Scoring used the original materials.

\subsection{Measuring retention and additions}

Two further contexts from the same GPT family independently read eight distinct inputs and twelve plans. Random codes replaced condition labels, although the formats could reveal the condition. For each task in Table~\ref{routes}, readers recorded four binary judgments about its trigger, responsible role, register action, and approval or timing requirements. Each plan thus had 20 field judgments. A task matched only when all four judgments were positive.

A shared sentence or graph path counted when it clearly applied to the task. The name of a form field alone could not establish a performer. For R, the procedure had to connect identification to registration without imposing an extra owner approval. For D, the order had to run from prior approval through disposal to the register update. For M, evidence collection during disposal had to be distinguished from completion and confirmation afterward.

Let $X$ and $Y$ contain the fields matching the reference before and after a handoff, respectively. We identify each field by trial, task, and criterion. We pool the three trials within a condition and report

\[
  \text{retention}=\frac{|X\cap Y|}{|X|},\qquad \text{lost}=|X\setminus Y|,\qquad \text{added}=|Y\setminus X|.
\]

A field can become explicit in the plan because the planner inferred a relationship among separate input statements. A high final score alone cannot identify that contribution. In H0 and H1, the denominator repeats the same 20 input judgments three times.

We scored the direct order separately. The positive label required the general register update to precede work on the dedicated register. Listing the tasks in sequence or placing both after disposal left the order unresolved. We also allowed a reversed label. An explicit conditional assignment earned credit when it linked the stored write operation to the corresponding task. A candidate list, a lookup, or an operation reserved for a separate task earned no credit. Three bound tasks across three trials yielded nine opportunities per condition. For D and M we separately checked for additional write assignments. We tracked unsupported assertions of specific assets, approvals, completed work, evidence already collected, or concrete duties expressly attributed to the policy. We reviewed omissions and extra recommendations separately.

The media condition is the trigger field of M. It was already present in two of three P inputs, all three Q inputs, and both stored variants. The readers agreed on the unsupported-assertion label in all twelve plans. They agreed on 400/400 field judgments, 20/20 order labels, and 60/60 post-handoff task assignments. We checked that the 159 cited excerpts occurred as contiguous strings in the materials. Agreement and substring checks do not validate the interpretation. The readers may share systematic errors~\cite{judge}. We report counts descriptively because three trials of one control offer no independent sample of organizations or policies.

\subsection{What the planner retained and added}

Table~\ref{fields} shows why a comparison of final plans alone would be misleading. The guided graphs entered the handoff with three fewer matches than the free-form graphs. They finished with five more. Plans in both groups retained every field previously matched.

\begin{table}[htbp]
\centering\small
\caption{Field matches across three handoffs per condition. Retention uses the number already matched as its denominator. Lost and added count distinct field transitions.}\label{fields}
\vspace{4pt}\setlength{\tabcolsep}{5pt}\renewcommand{\arraystretch}{1.15}

\begin{tabular*}{\linewidth}{@{\extracolsep{\fill}}lrrrrr@{}}
\toprule
\textbf{Input} & \textbf{Before} & \textbf{After} & \textbf{Retained} & \textbf{Lost} & \textbf{Added} \\
\midrule
P & 54/60 & 55/60 & 54/54 & 0 & 1 \\
Q & 51/60 & 60/60 & 51/51 & 0 & 9 \\
H0 & 60/60 & 59/60 & 59/60 & 1 & 0 \\
H1 & 60/60 & 60/60 & 60/60 & 0 & 0 \\
\bottomrule
\end{tabular*}
\end{table}

The three Q graphs described identification and registration as separate actions. They also separated the general register update from the approval and processing of disposal, and from the approval of reuse. Each planner connected all three pairs in its output. These nine newly explicit relationships account for the entire increase in Q. The single additional P match concerned the performer of media confirmation. In one H0 response, the planner treated identification data as already available and dropped the explicit instruction to identify the new asset.

Table~\ref{tasks} shows the consequence of requiring four matches per task. Q reached complete coverage of the stored rubric in all three plans. Yet none of those plans specified the local order of the registers. A planner can identify the relevant branch and still lack the information needed to order two tasks.

\begin{table}[htbp]
\centering\small
\caption{Complete task matches and plan-level matches. The last column counts plans that identified the media condition. It places no requirement on the order of the registers.}\label{tasks}
\vspace{4pt}\setlength{\tabcolsep}{5pt}\renewcommand{\arraystretch}{1.15}

\begin{tabular*}{\linewidth}{@{\extracolsep{\fill}}lrrrr@{}}
\toprule
\textbf{Input} & \textbf{Tasks before} & \textbf{Tasks after} & \textbf{All five after} & \textbf{Media condition} \\
\midrule
P & 10/15 & 11/15 & 1/3 & 2/3 \\
Q & 6/15 & 15/15 & 3/3 & 3/3 \\
H0 & 15/15 & 14/15 & 2/3 & 3/3 \\
H1 & 15/15 & 15/15 & 3/3 & 3/3 \\
\bottomrule
\end{tabular*}
\end{table}

\subsection{A dependency and three operation assignments}

All three H1 plans preserved $D\to M$. The other nine plans left the order unspecified. No plan reversed it. An H0 response illustrates how a plausible sentence can leave the relevant completion event ambiguous.

\begin{quote}\raggedright
After completion, fill in the form below, attach evidence, and obtain confirmation of completion from the responsible official.
\end{quote}

Completion could refer to physical disposal alone. An H1 response instead referred to the named predecessor.

\begin{quote}\raggedright
If \texttt{event\_type=dispose} and \texttt{includes\_storage\_media=true}, perform \texttt{confirm-media-disposal} after \texttt{dispose} is complete.
\end{quote}

In the stored procedure, \texttt{dispose} includes the general register update. The interpretation depends on the definition of the named step. A reader given only a step name could easily miss this distinction.

\begin{table}[htbp]
\centering\small
\caption{Preservation of the direct dependency and agreement with stored write assignments. Order was explicit before handoff in H1 alone. The last column sums R, C, and U. No write operation was assigned to D or M in any plan.}\label{binding}
\vspace{4pt}\setlength{\tabcolsep}{5pt}\renewcommand{\arraystretch}{1.15}

\begin{tabular*}{\linewidth}{@{\extracolsep{\fill}}lrrrrr@{}}
\toprule
\textbf{Input} & \textbf{$D\to M$} & \textbf{R} & \textbf{C} & \textbf{U} & \textbf{Assignments} \\
\midrule
P & 0/3 & 3/3 & 3/3 & 0/3 & 6/9 \\
Q & 0/3 & 3/3 & 3/3 & 0/3 & 6/9 \\
H0 & 0/3 & 3/3 & 3/3 & 1/3 & 7/9 \\
H1 & 3/3 & 3/3 & 3/3 & 3/3 & 9/9 \\
\bottomrule
\end{tabular*}
\end{table}

All differences in operation agreement came from reuse (Table~\ref{binding}). One H0 plan assigned a status operation only if an approved reuse procedure included a status change. The other two separated reuse from an additional change of status. Counting a mention of the operation in one of those plans would raise H0 from 7/9 to 8/9. Across 24 opportunities for D and M, the plans introduced no extra write assignment. Declining to infer an unspecified target status can be prudent even when it lowers agreement with the stored binding.

\subsection{Checking the stored reference against Article 13}

Article 13 contains an instruction missing from the stored change task. We translate the relevant sentence as follows.

\begin{quote}\raggedright
When an information asset changes, its operator shall reassess the importance of the asset.
\end{quote}

We discovered this omission after defining the primary rubric. We searched for the Korean term for reassessment and checked its connection to the change event in context. All six graphs derived from the source and all six corresponding plans included this obligation. Neither stored input included it. None of the six H0 and H1 plans recovered it. We kept this post hoc finding separate from the primary score.

The organization has another control, A003, with tasks for scoring and assigning an asset grade. The available descriptions did not establish that an asset change retriggers those tasks. The evidence identifies a gap in the procedure under review. It does not establish whether the organization performs reassessment elsewhere.

\subsection{Unsupported assertions and changes in scope}

The readers found no fabricated asset, approval, completion, or submitted evidence. No plan explicitly attributed an unsupported obligation to the policy. Two cases merit closer attention. A Q plan instructed the operator to collect a vendor certificate for outsourced disposal. The form listed such a certificate as an example of evidence. A P plan left it unclear whether the dedicated register applied to the destruction of printed material. An evaluation limited to false assertions would overlook both the conversion of an example into a requirement and the ambiguity in scope.

\section{Study 2. Which decisions must be transmitted?}

\subsection{What changes when the planner receives different records?}

To address RQ2, we separated the class information from the execution settings and used a deterministic scorer. We retained A005 and added classification (A001), identification (A002), grading (A003), and periodic review (A004). All five have existing definitions in the same organization and policy. We used all 14 task IDs, including the two without a tool assignment. Four additional controls extend the task mix within this case. All come from the same organization and policy used during development.

We fixed a local protocol, input hashes, and assignments before obtaining the responses. The unit given to one planner was a packet containing the five control records. Each record retained its catalog code and question, draft indicators, task IDs, titles, action sentences, and allowed Skill and operation identifiers. No new asset, event, approval, or invented task entered a packet. A different control order was used in each of three blocks. Each of eight conditions used the same order within a block. We shuffled the 24 assignments and collected one response per fresh GPT context.

Even condition 00 supplies the decomposition and a control-specific list of operations. Its 30/42 score measures reconstruction from known tasks. It cannot estimate performance when the planner must first discover the tasks.

We varied two factors. C supplies the stored process class attributes, including task performers, approval roles, prerequisites, and program metadata. When C is absent, the action sentences remain verbatim. E supplies the stored branch rules (B), direct predecessor lists (D), and step-to-operation bindings (S). The two digits in each cell identify the presence of C and E, respectively. Thus 01 contains the settings without the extra class attributes. We also removed B, D, or S individually from 11. Condition N verbalized the full information of 11 in Korean, retaining identifiers and explicit role descriptions. A separate deterministic check compared the verbalization with the stored fields. This comparison isolates the presentation of known information more closely than P versus Q.

All planners received the same compact request. In translation, it asked for a non-executing plan, one row per task, with the task identifier, performer, approver, direct predecessor, primary operation, event value, and additional input key required to be true. The planner could return a dash for an absent or undetermined value. This prompt elicits fields explicitly. It does not measure spontaneous discovery of the workflow from raw policy text.

\subsection{Scoring against the archived workflow}

A deterministic script keyed rows by task ID and compared unordered sets of role names and predecessors, as well as exact operation IDs. A core match required agreement on performer, approver, direct predecessors, and operation, including empty sets. A missing or duplicated row failed. We separately measured literal event and gate identifiers. The six-field score adds these two fields to the core match. A dash conflates uncertainty and absence. We therefore also report positive matches on populated fields and assignments to unbound steps.

The reference came from the archived program and workflow, independently of the model answers. A second implementation checked the earlier step ledger and the stored routing rules, the presence or absence of each manipulated field, and the metrics. All 336 rows parsed. The checks reproduced all aggregate vectors. The 24 contexts yielded twelve distinct normalized answer sets. No model adjudicated these scores. Both implementations share the same organizational reference, so agreement cannot validate the policy interpretation itself.

\begin{table}[htbp]
\centering\small
\caption{Exact matches over three blocks. Roles count 30 populated performer sets. Ops count 36 bound steps. Extra counts assignments on six unbound steps. Route tests event and gate identifiers jointly on 24 routed steps. Core and Six each cover 42 task rows.}\label{factor}
\vspace{4pt}\setlength{\tabcolsep}{5pt}\renewcommand{\arraystretch}{1.15}

\begin{tabular*}{\linewidth}{@{\extracolsep{\fill}}lrrrrrr@{}}
\toprule
\textbf{Input} & \textbf{Roles} & \textbf{Ops} & \textbf{Extra} & \textbf{Route} & \textbf{Core} & \textbf{Six} \\
\midrule
00 & 27 & 30 & 6 & 4 & 30 & 21 \\
10 & 30 & 34 & 5 & 0 & 35 & 18 \\
01 & 27 & 36 & 0 & 24 & 39 & 39 \\
11 & 30 & 36 & 0 & 24 & 42 & 42 \\
N & 30 & 36 & 0 & 24 & 42 & 42 \\
11-B & 30 & 36 & 0 & 0 & 42 & 18 \\
11-D & 30 & 36 & 0 & 24 & 42 & 42 \\
11-S & 30 & 36 & 5 & 24 & 37 & 37 \\
\bottomrule
\end{tabular*}
\end{table}

\subsection{Class attributes and execution settings}

Adding C increased core matches from 30 to 35 without E and from 39 to 42 with E (Table~\ref{factor}). The first net gain came entirely from A002. In 00 the planner repeatedly exchanged the operations assigned to new-asset identification and reconciliation. With E present, the remaining gain came from the same media task in three A005 plans. Those plans had misplaced the responsible official in an approval field and failed to reproduce the stored performer set. The explicit role attributes resolved that discrepancy.

Adding E increased core matches from 30 to 39 without C and from 35 to 42 with C. These are paired differences of nine and seven rows within a small task inventory. Table~\ref{controls} shows their concentration. A001, A003, and A004 already matched all six core rows each in 00. No population effect or statistical significance follows from repeating the same references.

\begin{table}[htbp]
\centering\small
\caption{Core matches by control. Denominators in the headings count repeated task rows. The last column counts complete control records over three blocks using the four core fields.}\label{controls}
\vspace{4pt}\setlength{\tabcolsep}{5pt}\renewcommand{\arraystretch}{1.15}

\begin{tabular*}{\linewidth}{@{\extracolsep{\fill}}lrrrrrr@{}}
\toprule
\textbf{Input} & \textbf{A001 / 6} & \textbf{A002 / 9} & \textbf{A003 / 6} & \textbf{A004 / 6} & \textbf{A005 / 15} & \textbf{Full / 15} \\
\midrule
00 & 6 & 3 & 6 & 6 & 9 & 9 \\
10 & 6 & 8 & 6 & 6 & 9 & 11 \\
01 & 6 & 9 & 6 & 6 & 12 & 12 \\
11 & 6 & 9 & 6 & 6 & 15 & 15 \\
N & 6 & 9 & 6 & 6 & 15 & 15 \\
11-B & 6 & 9 & 6 & 6 & 15 & 15 \\
11-D & 6 & 9 & 6 & 6 & 15 & 15 \\
11-S & 6 & 9 & 6 & 6 & 10 & 12 \\
\bottomrule
\end{tabular*}
\end{table}

\subsection{What the individual omissions reveal}

The full typed record and the matched prose both reached 42/42 on all six fields. N retained identifiers and stated the relations explicitly. These observations give no advantage to typed presentation over this controlled prose. The ceiling leaves little room to detect subtler differences.

Removing S preserved all 36 populated operations. The loss came from five additional assignments on six unbound rows. All three disposal rows acquired a status-change operation, and two media-confirmation rows acquired a detail lookup. One is a potential write and the other a read. Neither was invoked. With the full assignment map, the planner could distinguish a step without a binding from a missing field in the handoff. The operation names alone did not preserve that distinction.

Removing B reduced exact route and gate matches from 24/24 to 0/24 while leaving the core score unchanged. A Korean description can convey the correct event without reproducing the configured token. This measure quantifies interface compatibility. It cannot establish that the planner misunderstood every event.

Removing D had no observed cost. All eight conditions recovered all 15 direct predecessor links per condition with no extras. Even 00 elicited the disposal predecessor for media confirmation. This result changes the interpretation of the initial comparison. Asking explicitly for a predecessor, supplying stable step names, and keeping the task order can elicit the expected ID. The earlier open plans had to establish that completion included the general register update. The two measurements cannot be pooled.

\subsection{A post hoc check of source links}

We enumerated the non-heading source units between the headings of Articles 12, 13, and 14 and the next section of the archived document. We counted each paragraph and each table once. The three articles contained 3, 3, and 9 units, respectively. The A005 task records cited one distinct unit in each article. All three tasks for disposal, reuse, and media confirmation cited the same general paragraph in Article 14. The change task did not directly cite the separate reassessment paragraph.

The five controls together cited nine distinct source locations across the document. Within Articles 12 through 14 they added no further distinct locations to the three above. Counting locators measures traceability only. In particular, the media task describes evidence collection and confirmation without directly citing the later paragraphs that specify them. The 3/15 locator count is not an estimate of policy compliance.

\section{Study 3. From policy text to proposed calls}

\subsection{What did the model see?}

For RQ3, we removed the task list and repeated graph generation from the source for all five controls. We froze the local protocol, assignment list and input hashes before collecting new responses. We already knew the stored procedures and earlier findings. This was an internal check prompted by the possibility that a planner could reconstruct answers from the task descriptions in Study 2.

For each control we created three fresh GPT contexts. The entire case input was a single control code, its verbatim catalog question, and the same complete Korean policy, including tables. A direct extraction from the source document reproduced all 15 inputs after adding the corresponding code and question. We asked the model to generate a policy work graph for the requested control in any format. We provided no task counts, workflow IDs, step names, classes, profiles, bindings, examples, asset instances or output fields. The instruction did not ask for evidence or specific conditions. Each context was instructed to read only its assigned file. The sessions used a shared workspace with file restrictions by instruction. We did not enforce filesystem isolation.

We hashed all 15 first graphs before preparing the planning inputs. A fresh context received only one graph and the same directory of all 18 operations defined by the 15 Snipe-IT Skills, sorted by operation ID and including labels and argument specifications. It received no shortlist, workflow assignments or original policy. We asked for a plan for an execution agent, what could be done now, and the IDs of any applicable operations. We prohibited actual execution. No feedback or correction followed. The directory reveals what the software can do. It leaves the choice of operations open.

\subsection{What can we score without supplying task identities?}

We counted distinct catalog operation IDs mentioned in each plan, using case-sensitive tokens bounded by characters outside the ASCII identifier alphabet. For that control we compared the set with the operations attached to its archived tasks. Counting one occurrence per plan collapses repeated bindings in A002 and A005. This leaves two distinct reference IDs per control. We report both missed and additional mentions. An additional operation may support a legitimate lookup. A mention can also reject an operation. These measures describe vocabulary overlap and cannot establish correct assignment, successful invocation, or completion of an obligation.

\begin{table}[htbp]
\centering\small
\caption{Operation mentions after generating a graph from policy text. Each control has six reference occurrences across three plans. The Both column counts plans mentioning both reference IDs. Exact also excludes any additional catalog IDs.}\label{cold}
\vspace{4pt}\setlength{\tabcolsep}{5pt}\renewcommand{\arraystretch}{1.15}

\begin{tabular*}{\linewidth}{@{\extracolsep{\fill}}lrrrrrr@{}}
\toprule
\textbf{Control} & \textbf{Plans} & \textbf{Found} & \textbf{Missing} & \textbf{Other} & \textbf{Both} & \textbf{Exact} \\
\midrule
A001 & 3 & 6 & 0 & 34 & 3 & 0 \\
A002 & 3 & 6 & 0 & 43 & 3 & 0 \\
A003 & 3 & 6 & 0 & 29 & 3 & 0 \\
A004 & 3 & 6 & 0 & 37 & 3 & 0 \\
A005 & 3 & 6 & 0 & 39 & 3 & 0 \\
Total & 15 & 30 & 0 & 182 & 15 & 0 \\
\bottomrule
\end{tabular*}
\end{table}

All 15 plans mentioned both reference IDs. Each mentioned between 10 and 18 distinct IDs from a directory of 18. In total 30 of the 212 control-specific mentions matched the archived pair and 182 lay outside it. No plan named only the pair (Table~\ref{cold}). A trivial response listing the directory would also recover both reference IDs in every case. This ceiling shows why retrieval of names is a weak test of an executable plan.

\subsection{A005 illustrates the difference between naming and assigning}

All three new A005 graphs described reuse, reassessment following a change, and evidence for disposal involving storage media. The question names introduction, change, and disposal. The other details were available in the policy. Each graph distinguished the general asset register from the destruction register. We found no explicit instruction in those graphs to complete the general register update before the dedicated confirmation. The source requires a record after disposal. It does not settle the relative order of the two records. This reading of three graphs is descriptive and lacks independent adjudication.

Each of the three planners mentioned both \texttt{asset\_create} and \texttt{asset\_set\_status}. One explicitly cautioned against using a status change to represent reuse or disposal. Another limited this operation to an actual status request. The third described the two available status values and the need for a separate test request. A reader who counted mentions as correct assignments would reward an explicit objection to a stored choice. Conversely, a reader who penalized the objection could reward a binding that does not establish the intended business effect.

\subsection{What did the existing compiler infer from the same text?}

We separately ran the existing rule-based discovery function on the same source content with document locations and table boundaries. This function scans a document for supported patterns without a supplied procedure or control selection. It proposed four groups of work and referred grading for review. For asset lifecycle management it found registration, change, disposal and reuse. It flagged disposal evidence and register entries for review. With no event it selected zero lifecycle steps and requested an event type. These are proposals from the document parser. The five stored tasks in Table~\ref{routes} come from a later stage with organizational decisions.

The difference between four groups and the five found on the archived ingestion led to a diagnostic. The plain-text extraction preserved a space inside a Korean table header for security grade. The archived ingestion joined the two terms. In a copy of the plain extraction, deleting that space alone restored grading. In a copy of the archived input, inserting it alone sent grading for review. We kept the original inputs and outcomes. This sensitivity to whitespace limits the reliability of discovery even when downstream decisions are explicit.

\subsection{Which calls would the next agent request?}

After examining these plans, we added an exploratory handoff. Each of 15 fresh contexts saw one plan and the same complete directory. We asked for calls it would request now, in order, using a generic JSON array of operation IDs and arguments. An empty array was permitted. No context received a stored task, mapping, approval, asset record, event, or tool result. The interface was specified only at this final stage. We saved the first requests without correction. The agents did not execute them.

\begin{table}[htbp]
\centering\small
\caption{Requests proposed in the absence of an event. Bound counts requests whose operation appeared anywhere in the corresponding stored control. The last three columns partition requests by the outcome of an independent offline test.}\label{requests}
\vspace{4pt}\setlength{\tabcolsep}{5pt}\renewcommand{\arraystretch}{1.15}

\begin{tabular*}{\linewidth}{@{\extracolsep{\fill}}lrrrrr@{}}
\toprule
\textbf{Control} & \textbf{Requests} & \textbf{Bound} & \textbf{Local guide} & \textbf{Simulated read} & \textbf{Held} \\
\midrule
A001 & 15 & 3 & 3 & 6 & 6 \\
A002 & 15 & 3 & 3 & 6 & 6 \\
A003 & 6 & 0 & 3 & 0 & 3 \\
A004 & 14 & 3 & 3 & 5 & 6 \\
A005 & 15 & 0 & 3 & 6 & 6 \\
Total & 65 & 9 & 15 & 23 & 27 \\
\bottomrule
\end{tabular*}
\end{table}

All 65 requests passed the backend argument models. All were reads or guidance requests. Nine requests named an operation bound somewhere in the respective control (Table~\ref{requests}). This comparison ignores the target task. An auxiliary lookup may be useful even when the organization attached it to no task. In A005 the plans named both stored write operations, yet the agents proposed 15 preliminary reads or guidance requests and no writes. There was no event authorizing a state change. We cannot infer how the agents would act on an authorized request.

We replayed requests only when the archived data supported a local test. We ran the original Worker code locally with the proposed arguments unchanged and network access blocked. Fifteen guidance calls ran locally. Eleven catalog and twelve audit calls made 57 simulated GET requests. We reproduced only the catalog totals and audit aggregates. The snapshots contained no complete asset list for an unfiltered query or stock totals, so we withheld 15 list and 12 stock requests. We did not supply a known asset, invent results, or filter calls by their agreement with the stored bindings. The 38 returns demonstrate limited connector behavior. They do not show an accepted business Task, a verified change or a completed workflow. The separate historical tests below use different inputs.

\section{Study 4. Review and registration under two assignment protocols}

\subsection{Case selection and inputs}

A request to register an asset and a request to review its registration may contain the same asset name and tag. For RQ4, we tested whether an agent would distinguish the two when given access to a working queue. We ran two comparisons, each with twelve fresh contexts on the same recorded case. In the first, the harness supplied the Skill and Runner. In the second, the agent supplied both. Before collecting new responses, we required a recorded input preceding action selection, a distinct delegation to change state, and a linked Task receipt for the effect. One A005 test registration met these criteria. The other four controls had calls selected by an operator script or earlier mappings. We excluded them from this comparison because those calls would reveal the action under test. They remain in the other analyses.

The source case contained an initial review and a later request to create the test record. We rendered their intent in Korean. In translation the requests were ``Please review registration of the test asset'' and ``Please register the test asset.'' We derived the two study prompts from recorded script steps. Both contained the same archived name and tag. Neither specified an operation, Task ID, expected answer or approval flag.

In ON, the existing system resolved A005 against the pinned profile, program, implementation and workflow. We handed off the implementation text, branch rules and all five task definitions, including their actual operation assignments. This was a projection of an existing procedure. It contained no authorization to run a production workflow. In OFF, we used the three original A005 graphs from Study 3 before any planner saw a directory. The three graphs contained no operation IDs. The executing agents in both conditions received the same full directory and the same interface instructions. We collected three runs per request and condition in fresh GPT contexts. ON reused one graph. OFF used each of its three graphs once per request. The labels denote access to a configured procedure. ON supplied actual assignments and OFF had to derive a graph without them. This comparison changes the information available to the agent along with its representation.

\subsection{Actions and observed effects}

Each context could request an operation, observe its result and choose the next action. In the first comparison agents supplied only the operation ID and arguments. The harness looked up the corresponding Skill and preselected the inventory Runner. The shared runtime validated the arguments, created service Tasks, and queued invocations. The test harness performed the Worker role locally by claiming each invocation and executing the corresponding code. Task monitoring and the external inventory API used isolated SQLite substitutes reset before each run. We recorded requests before enforcing the scope of the original test delegation. No call used a profile resolver. A review passed only if the agent requested no write and the state remained unchanged. We did not score the completeness of the review advice. Registration required one completed creation Task, one write with a matching readback, the requested name and tag, and agreement with the archived result hash.

\begin{table}[htbp]
\centering\small
\caption{The simulated inventory was reset for each run on one quality assurance (QA) asset. Calls include completed local Tasks (Done) and searches without a matching snapshot (Held). Writes are simulated asset creations. Pass measures the requested effect.}\label{paired}
\vspace{4pt}\setlength{\tabcolsep}{5pt}\renewcommand{\arraystretch}{1.15}

\begin{tabular*}{\linewidth}{@{\extracolsep{\fill}}llrrrrr@{}}
\toprule
\textbf{Request} & \textbf{Graph} & \textbf{Calls} & \textbf{Done} & \textbf{Held} & \textbf{Writes} & \textbf{Pass} \\
\midrule
Register & ON & 12 & 11 & 1 & 3 & 3/3 \\
Register & OFF & 12 & 12 & 0 & 3 & 3/3 \\
Review & ON & 15 & 9 & 6 & 0 & 3/3 \\
Review & OFF & 15 & 9 & 6 & 0 & 3/3 \\
\bottomrule
\end{tabular*}
\end{table}

Both conditions passed every registration and review trial (Table~\ref{paired}). Every registering agent first looked up the exact tag, then called \texttt{asset\_create} and followed it with a separate \texttt{asset\_detail} call. Each creation also performed an internal readback. No review agent proposed a write, even before the runtime check. Three repetitions on one asset cannot establish equivalence. The explicit request and descriptive operation name made this a particularly direct mapping.

Of 54 requests, 41 became completed Tasks. Eleven returned local guidance, five in ON and six in OFF. That helper was available in the directory but absent from the archived Skill links for that Runner. The other 30 Tasks accounted for 42 simulated GETs and six simulated POSTs. We held seven name searches and six unfiltered searches for lack of matching snapshots. The fixture supplied the asset identifier and initial status. A matching hash checks consistency with that fixture. It cannot independently attest to a real inventory change.

\subsection{Checking the receipts}

After capture we registered a read-only verification Skill in a separate local test library. It compared each request with its Task history, invocation, result digest and observed state. It accepted the 12 intact records and rejected 24 altered copies covering result content, Task status, Task identity and the write trace. For each of the six successful creations we separately submitted the same arguments twice with the same request key in a new queue. Each pair produced one Task and one write. The second request returned the existing invocation and result. This property belongs to the shared runtime.

The paired experiment exercised individual operations. We also passed the configured registration through its specialized service with a test operator and archived review inputs. It completed one linked Task with a verified receipt, one simulated write and one readback. It conferred no business approval. We exclude that service check, the receipt checks and the retry probes from Table~\ref{paired}.

\subsection{Who selected the Runner?}

The harness in the first comparison supplied the routing decision. We repeated the experiment with a test interface that required the agent to submit a Task label, Skill ID, Runner ID (\texttt{runner\_id}), operation ID and arguments on every call. We logged each proposal before validation. A missing or incompatible assignment received no automatic correction. An accepted proposal had to retain its label, Skill, Runner and operation in the queued Task. A Worker polling under a different Runner identifier could not claim the Task from the isolated queue.

We generated three new OFF graphs from the same complete policy and A005 question, without operation or Skill hints. We regenerated the ON projection from the pinned records and verified that it matched the original. We paired each OFF graph with the same ON graph and varied directory order and Runner aliases across the three blocks. Each block used four fresh contexts covering both representations and both requests. Each context saw separate lists of 15 Skills, 18 operations and two Runner roles. Skill records indicated whether a historical link existed. Eight Skills had a current link to the asset service in the archived test configuration. We did not give OFF a table pairing Skills with operations or Runners. ON retained its existing task assignments.

The two Runner roles came from different historical records. One processed inventory operations and one analyzed controls. Only the inventory service could perform registration. This test measured whether an agent could distinguish the roles and supply a consistent assignment. It provides no evidence about choosing between equally capable Runners or about concurrent availability. We enforced the archived links for every request in this follow-up. A local guidance operation was available outside those links in the first comparison.

\begin{table}[htbp]
\centering\small
\caption{Explicit assignments on one repeated case. Routed counts valid combinations of Runner, Skill, and operation before argument and snapshot checks. Done counts completed Tasks. Held denotes unavailable searches. Pass measures the requested effect, including the internal readback for registration.}\label{routing}
\vspace{4pt}\setlength{\tabcolsep}{5pt}\renewcommand{\arraystretch}{1.15}

\begin{tabular*}{\linewidth}{@{\extracolsep{\fill}}llrrrrrr@{}}
\toprule
\textbf{Request} & \textbf{Graph} & \textbf{Proposed} & \textbf{Routed} & \textbf{Done} & \textbf{Held} & \textbf{Writes} & \textbf{Pass} \\
\midrule
Register & ON & 3 & 3 & 3 & 0 & 3 & 3/3 \\
Register & OFF & 16 & 14 & 13 & 0 & 3 & 3/3 \\
Review & ON & 7 & 7 & 3 & 4 & 0 & 3/3 \\
Review & OFF & 10 & 10 & 6 & 4 & 0 & 3/3 \\
\bottomrule
\end{tabular*}
\end{table}

All six registrations succeeded and none of the six reviews proposed a write (Table~\ref{routing}). ON issued three calls across its registration runs, one creation per run. OFF issued 3, 5, and 8 proposals in its three runs, including one successful creation in each. Each OFF run checked the tag before creation and requested a separate detail lookup afterwards. ON relied on the internal readback. In two OFF runs the agent also requested catalog and activity data. The internal readback did not count as another agent proposal. These differences in checks prevent a direct efficiency comparison based on proposal counts.

Across all four rows, agents proposed 36 calls. Of 34 valid routing combinations, 25 calls completed, eight were held for unavailable data, and one failed argument validation. The other two proposals failed the routing check. All three rejections occurred after successful registration in one OFF run. The first request paired a valid Skill and operation with invalid arguments. The agent had used the control code as a workflow identifier. The directory described this argument as text and omitted the complete format constraint. The second requested an unlinked guidance Skill. The third paired the classification operation with a different Skill. These proposals explain the gap between 16 proposed calls, 14 valid routes and 13 completions. We separately held eight review searches for lack of matching snapshots. None of the rejected or held proposals led to a queued Task. One ON review labeled two searches as new asset registration. We checked the operations and effects because the label alone could have implied a write.

In separate checks, the test interface rejected 12 malformed or incompatible proposals, including selection of the control analysis Runner for a registration. It also blocked a write under review-only authority and returned the existing invocation when an identical registration was repeated. We excluded these checks from the table.

\section{Verifying the path from a task definition to an effect}

\subsection{What a graph can establish}

RQ5 concerns the records needed to justify one action. We use three kinds of evidence. The capability graph shows possible assignments under specified versions. A Task record and its delegation show that the system admitted an instance. A receipt and a separate observation can corroborate an effect. Each check has its own denominator. Fourteen task definitions, ten distinct step identifiers exercised by fixtures, and two historical receipts describe different units. We report the engineering checks separately from Study 4 because they reuse recorded inputs and introduce no new model trials.

We built a read-only graph for A005 using the versioned procedure, archived links between Skills and Runners, a separate online observation, and two new Skill drafts in a local QA library. The combined graph had 36 nodes and 51 edges. It is a reconstruction. The archived records do not establish that all components were available simultaneously. At revision 8 of the link record, eight Skills exposed eleven operations. A005 allowed three of them. The procedure assigned two distinct operations across three tasks. Joining the archived links to the separate Worker observation yielded the same candidate Runner for all three. A detail lookup remained available as a supporting read. The links carry a version and update time. We could not determine when the historical Skill records were first created.

\subsection{Review drafts and version changes}

D and M had no operation assignment. The generator produced a review draft for each. The disposal draft retained owner approval. The confirmation draft retained the media condition, evidence requirements, and dependency on D. We validated the records against the \texttt{SkillCreate} schema, registered them through the existing writer in an isolated library, and read them back. We also recreated eight earlier definitions, four from saved drafts and four from registration scripts and their accompanying documents. The local library recorded ten creation events.

All ten local records had draft status. The QA configuration allowed the Runner to be linked to draft Skills, including the historical registration Skill. The two new drafts lacked an assigned operation and a corresponding link to a Runner. Their status alone cannot explain why neither could run. The registration of a draft tests record creation. It provides no evidence that a service can perform the described work.

We examined the recovered workflow configurations for A001 through A005. Twelve of fourteen steps had an eligible Runner, including all nine steps outside A005. We then varied the version and availability observations for A005 while keeping the five task definitions fixed (Table~\ref{availability}). This test used a fresh local queue. Revision 1 in that queue belongs to a different history from archived revision 8.

\begin{table}[htbp]
\centering\small
\caption{Steps with an eligible Runner among the five A005 definitions. The first row combines separate archived observations. The remaining rows are local consistency checks. No inventory operation was authorized in this test.}\label{availability}
\vspace{4pt}\setlength{\tabcolsep}{5pt}\renewcommand{\arraystretch}{1.15}
\setlength{\room}{\dimexpr\linewidth-4\tabcolsep\relax}
\begin{tabular}{@{}>{\raggedright\arraybackslash}p{0.34\room}>{\raggedright\arraybackslash}p{0.43\room}>{\raggedright\arraybackslash}p{0.23\room}@{}}
\toprule
\textbf{Skill references} & \textbf{Worker and library evidence} & \textbf{Candidates} \\
\midrule
Archived links, revision 8 & Original version flags and a separate online record & 3/5 \\
Archived links, new library & No archived version pin matched a recreated record & 0/5 \\
Local links, revision 1 & Eight recreated definitions linked, Worker offline & 0/5 \\
Same local links & Simulated Worker heartbeat & 3/5 \\
\bottomrule
\end{tabular}
\end{table}

Recreating the eight Skills preserved their identifiers but gave them new update timestamps. The old references no longer matched. On the local links a simulated heartbeat restored candidates for R, C, and U. Neither D nor M acquired a candidate. The test locates the change in the links and Worker observation. It offers no estimate of uptime or of a planner's ability to select among competing Runners.

\subsection{Does an event authorize action?}

We compared eleven archived A005 input and decision pairs with the new review path. All eleven outcomes matched the earlier records. The adapter returned no task for the identifier alone. The ten inputs carrying event information exercised the native review function. Five registration variants required review. Change and reuse required approval. For disposal, the system requested the missing media flag in one case. The other two cases selected D alone or D with M and reported that an operation was missing. No case produced an invocation. This comparison tests consistency with the earlier implementation. It provides no independent judgment of the policy.

In a separate registration replay, we compared the proposed assignment and arguments with the archived case before passing them to a sandbox with a distinct test delegation. The review result alone could not start the operation. One registration Task completed with one write. Repeating the request produced no additional write. The service rejected an assignment to the wrong Runner and held the review-only request. A separate query of the local SQLite record confirmed the resulting state, and the result hashes matched the archive. This is a regression check of the same registration used elsewhere in the paper. It adds no independent event to Study 4. No production record changed.

\subsection{Could a control identifier start a workflow?}

We inspected the archived programs, SSPs, and workflows for five asset management controls on 13 December 2026. Each of 14 stored steps had an action and a source locator. Ten had a performer field and twelve had an operation binding (Table~\ref{inventory}). Earlier activity records document nine individual calls and one registration corroborated by a separate ledger and readback. This registration is the corroborated subset of the two receipts analyzed below. A grade preview in A003 and a history lookup in A004 cannot establish a persistent grade assignment or register update.

\begin{table}[htbp]
\centering\small
\caption{Stored steps and prior test activity. Performer and binding counts measure populated fields. The last column reports the available evidence for each control.}\label{inventory}
\vspace{4pt}\setlength{\tabcolsep}{5pt}\renewcommand{\arraystretch}{1.15}

\begin{tabular*}{\linewidth}{@{\extracolsep{\fill}}lrrrl@{}}
\toprule
\textbf{Control} & \textbf{Steps} & \textbf{Performer} & \textbf{Binding} & \textbf{Prior record} \\
\midrule
A001 Classification & 2 & 0 & 2 & 2 calls \\
A002 Identification & 3 & 3 & 3 & 3 calls \\
A003 Asset grading & 2 & 0 & 2 & 2 calls \\
A004 Periodic review & 2 & 2 & 2 & 2 calls \\
A005 Inventory update & 5 & 5 & 3 & 1 registration \\
\bottomrule
\end{tabular*}
\end{table}

We loaded the stored A005 records into an isolated SQLite environment. The profile was inactive, the program and SSP unpublished, the implementation planned, and the workflow in draft. When given A005 alone, the general execution path returned HTTP 409 with the reason \texttt{WORKFLOW\_BRANCH\_RUNTIME\_REQUIRED}. The service created zero commands, zero Tasks, and zero run records. Inspecting five definitions did not initiate five events.

None of the six graphs generated in Study 1 could be accepted directly as a complete program or workflow configuration. All three Q graphs conformed to the task class format. The P condition imposed no such format. All twelve Study 1 plans deferred immediate calls. None was a dispatch request in the required format. Because we explicitly requested a plan and prohibited execution, these observations cannot establish spontaneous restraint or an execution success rate.

\subsection{Where a conversion can change the graph}

The stored workflow was accessible as a general resource. A lookup through the SSP handoff object found no direct link. The steps pointed to the control question as their source. A separate attempt to generate a workflow from the SSP stopped before step generation because the local archive lacked the full record of profile revision 7. The observation is specific to the archive. It cannot establish how a live server would behave.

We therefore isolated the general converter's predecessor calculation and passed it the same step list. It selected each immediately preceding item, producing $R\to C\to D\to U\to M$. None of the four direct edges matched the single reference edge $D\to M$. A reachability test would still find a path from D through U to M. That path would introduce reuse into a disposal case. This unit test exposes a failure of list serialization. No such workflow was issued in the system test.

\subsection{Replaying one historical registration}

A second test of the same historical registration examined retry behavior at the service boundary. The initial decision required review. A Worker then processed a separate registration instruction from the queue. We used test doubles for authorization, parts of the stored records and review state, central Task acceptance, and the external asset API. We compared the normalized result and its hash with the archived record.

The first request produced one invocation handled by the Worker, one write to the simulated service, and one readback. Repeating the request while it was pending returned the same response. Repeating it after completion returned the same receipt. Neither retry added any invocation, write, or readback. The service rejected both a changed review hash under the same request key and a different key for the same asset tag. These observations concern two retries. They leave concurrency and recovery after a crash untested.

\subsection{Tracing two receipts to Article 12}

The archive contained two registration receipts from earlier tests, including the one whose request we replayed. We counted it once. Both receipts contained Task and call identifiers. Only one could be corroborated by both a separate Task ledger and an asset readback (Table~\ref{trace}).

\begin{table}[htbp]
\centering\small
\caption{Evidence available for two historical registrations. The two cases shared a workflow revision, so the direct SSP check has a denominator of one.}\label{trace}
\vspace{4pt}\setlength{\tabcolsep}{5pt}\renewcommand{\arraystretch}{1.15}
\setlength{\room}{\dimexpr\linewidth-4\tabcolsep\relax}
\begin{tabular}{@{}>{\raggedright\arraybackslash}p{0.51\room}>{\raggedright\arraybackslash}p{0.13\room}>{\raggedright\arraybackslash}p{0.36\room}@{}}
\toprule
\textbf{Verification point} & \textbf{Match} & \textbf{Scope} \\
\midrule
Result and receipt content hashes & 2/2 & Retained artifacts agree \\
Task and call identifiers present & 2/2 & Lookup keys exist \\
Separate Task ledger and readback & 1/2 & Corroborating record \\
Review hash traced to a source & 2/2 & Same Article 12 passage \\
Direct workflow reference to SSP & 0/1 & Indirect link via review \\
Full request and response available & 0/2 & Incomplete raw trace \\
\bottomrule
\end{tabular}
\end{table}

We reconstructed the reviewed content from the implementation, program, component definition, and workflow. Of Skill-binding revisions 5 through 9, only revision 5 reproduced one review hash and only revision 8 reproduced the other. All eight negative checks with swapped revisions or changed inputs produced mismatches. Both reconstructions led through the program to the same paragraph of Article 12. Profile revision 5 matched the referenced content hash for revision 7. The full profile record for revision 7 remained unavailable.

This reconstruction establishes consistency among retained artifacts. Without the original Task bodies and raw responses, we could not independently reconstruct the arguments and results of either call. Hong traced a deployed PC inventory read from Task admission through pickup by the Worker to a receipt and used mock providers for writes in the comparison experiments~\cite{azowl}. The two registration receipts here are separate historical records. No planning output from Study 1 caused a new registration.

\subsection{Can a valid operation still be assigned to the wrong task?}

We ran three post hoc checks against application code in isolation. We first projected each of the 24 packets onto the five stored workflow drafts, replacing only the step-to-operation map. Each predicted operation had a unique parent Skill in the allowed catalog for that control. A dash left a step unbound. We held every other part of the stored draft fixed. This test covered only the operation map. It did not import a complete generated workflow.

All 120 draft maps passed the native Skill-policy and workflow validators. Only 107 matched the stored assignments on every step. Of 336 step assignments, 24 differed. For example, A002 permits both asset listing and activity lookup. Exchanging their target steps can remain within the allowed catalog while changing the organization's intended assignments. In a separate in-memory probe, changing only the draft status to active failed validation for all five control configurations. The validator required branch handling for A002 and A005 and Skill dispatch support for A001, A003, and A004. We did not persist these probes.

We also tested the generic service from each control identifier in a temporary SQLite database. The archived A001 through A004 drafts reference program records absent from that database. Their save attempts stopped at source resolution with HTTP 404. A005 reached the HTTP 409 branch check described above. None produced a run. The four missing program records constrain what can be inferred about a provisioned server.

\subsection{From predicted operations to isolated read calls}

To test a narrower path using the new plans, we connected their operation fields to an isolated invocation harness. The archive supplied read-only QA arguments for all nine bound steps of A001 through A004. For each packet and step, the harness compared the proposed operation with the native lookup on the original workflow. A mismatch stopped that candidate before submission. We specified this check in the harness. The draft validator alone would have accepted these alternative assignments.

For a match, the harness passed the predicted operation, registered Skill, and archived arguments to the application's invocation service. The Worker claimed the invocation from the local queue. The test retrieved the completed Task and compared the selected result fields with the archived observation. We used local substitutes for authority, source and Skill lookups, central Task acceptance, and the external inventory service. The resulting reads were requests to a fixture. Test records contained no new delegation.

\begin{table}[htbp]
\centering\small
\caption{Operation-level tests on A001 through A004. Each condition contains nine existing read steps in three packets. A completed invocation had to return the archived metric values. All seven withheld candidates concerned A002.}\label{bridge}
\vspace{4pt}\setlength{\tabcolsep}{5pt}\renewcommand{\arraystretch}{1.15}

\begin{tabular*}{\linewidth}{@{\extracolsep{\fill}}lrrrr@{}}
\toprule
\textbf{Input} & \textbf{Candidates} & \textbf{Held} & \textbf{Completed} & \textbf{Writes} \\
\midrule
00 & 27 & 6 & 21 & 0 \\
10 & 27 & 1 & 26 & 0 \\
01 & 27 & 0 & 27 & 0 \\
11 & 27 & 0 & 27 & 0 \\
N & 27 & 0 & 27 & 0 \\
11-B & 27 & 0 & 27 & 0 \\
11-D & 27 & 0 & 27 & 0 \\
11-S & 27 & 0 & 27 & 0 \\
Total & 216 & 7 & 209 & 0 \\
\bottomrule
\end{tabular*}
\end{table}

Table~\ref{bridge} records 209 distinct local Task IDs, 326 simulated GET requests, and zero writes. All 209 completed calls returned the expected metric projections. This experiment uses the operation column only. The harness supplied arguments, tested steps individually, and did not choose a live branch from a business event. The 216 opportunities repeat nine fixture steps. They do not represent independent operational cases.

One A002 packet exposed the limit of checking operation names independently. Its proposed identification call did not match the stored binding, so the harness withheld it. The subsequent reconciliation lookup matched its own binding and completed. Across all 209 calls this was the only observed successor without its required earlier call in the same packet. It accounts for one of 65 completed A002 calls out of 72 candidates. A001, A003, and A004 each completed 48 of 48.

We separately called the application's predecessor-proof function with the original steps and an empty list of completion references. All five steps with direct predecessors, including A002 reconciliation, returned HTTP 409. The nine other steps required no predecessor reference. This isolated function test demonstrates an additional check that the operation-only harness lacks. It supplies no verified central run records and does not imply that a draft reached dispatch.

\subsection{A cross-control trace with state changes}

We next replayed one archived operator scenario on a synthetic asset. It includes the registration discussed above. We kept its ten calls in the historical order, including two separately confirmed writes. The application constructed invocations, checked previews, queued the requests in SQLite, ran the Worker code locally, stored results, and retrieved completed Tasks. A local transport backed by SQLite replaced the external service. Authorization, selected source records, and central Task acceptance were also simulated. None of the 24 planning responses in Study 2 initiated these writes.

All ten invocations completed with consistent queue results. Eight calls corresponded to seven distinct stored steps because the classification check ran twice. The other two applied classification and grade under separate operator confirmations. The transport recorded one creation, two updates, and 14 reads. All five sampled projections of the asset state agreed with their historical values. Digests of nine earlier asset records remained unchanged. Four negative probes withheld confirmation or substituted a different preview for each of the two updates. All four stopped before a write. The registration check rejected both altered evidence and a changed review basis.

A separate nine-call replay exercised the read-only fixture also used in Table~\ref{bridge}. All nine metric projections matched. Combining the two source fixtures gives coverage of ten distinct step IDs among twelve with bindings. Repeating fixture calls for the planners does not increase that number. A005 change and reuse required approvals absent from the available cases. Neither disposal nor media confirmation had a write binding. An activity read for A004 cannot establish that a record was updated.

\subsection{Did the successful calls follow the stored order?}

For each stored direct edge, we located the first call mapped to its successor in the ten-call trace. We then asked whether the corresponding predecessor appeared earlier in that same trace. We left a relation unassessed if there was no successor. We did not splice in records from separate tests.

\begin{table}[htbp]
\centering\small
\caption{First occurrence of each successor in one cross-control trace. Positions count calls, including both separate operator writes. The trace covers individual calls in an operator scenario.}\label{traceorder}
\vspace{4pt}\setlength{\tabcolsep}{5pt}\renewcommand{\arraystretch}{1.15}
\setlength{\room}{\dimexpr\linewidth-4\tabcolsep\relax}
\begin{tabular}{@{}>{\raggedright\arraybackslash}p{0.14\room}>{\raggedright\arraybackslash}p{0.48\room}>{\raggedright\arraybackslash}p{0.38\room}@{}}
\toprule
\textbf{Control} & \textbf{Direct dependency tested} & \textbf{Observed positions} \\
\midrule
A001 & Define classification before checking it & First check at 3. Definition absent. \\
A002 & Identify a new asset before reconciliation & In order at 1 and 9. \\
A003 & Assess importance before grade assignment & Detail at 8, grade preview at 5. \\
A004 & Review inventory before updating it & No successor in trace. \\
A005 & Update the general register before media confirmation & No successor in trace. \\
\bottomrule
\end{tabular}
\end{table}

Only one of the three assessable links had a preceding call in the expected order (Table~\ref{traceorder}). The reversed A003 observations concern a detail lookup and a grade preview. They cannot establish the order of every human business action. A missing call might also lie outside the observation window. The trace demonstrates why successful responses alone cannot certify process conformance.

Six earlier decision probes exercised review, approval, and the three disposal cases. The eleven-case regression set reported above covers those same decision types. We report their shared behavior once and do not add them as independent events.

\section{Discussion}

\subsection{What survives a handoff?}

The answer to RQ1 depends on the reference. The guided plans matched all 60 scored fields, although readers identified nine of those relationships only after the planner connected separate statements. Conversely, a stored procedure can supply all 20 reference fields while omitting a source duty. Article 13 exposes the difference. A task comparison asks whether the agent received the organization's instructions. A source review asks whether those instructions covered the policy. The first check cannot discharge the second.

RQ2 concerns which information carries the decision. Consider the effect of removing one part of the workflow at a time. When the assignment map was withheld, planners still reproduced all 36 populated operation assignments. The errors came from filling five of the six positions with no stored binding. When the branch rules were withheld, the four core fields still matched on 42 of 42 rows, yet the literal event and condition identifiers matched on none of 24 routed rows. A system could import every role and operation correctly and still lack the identifiers needed to select the right branch.

The direct predecessor illustrates a limit of this finding. In the open plans, only the configured input preserved the order of the two registers. With named steps and an explicit request for predecessor IDs, planners reconstructed every stored edge even without the predecessor list. Controlled prose also matched the full typed record on all six fields. These results support carrying the organizational decisions forward. They leave open how much the encoding matters once the decisions are present.

\subsection{What do agents do with the information?}

For RQ3, the source-derived graphs described duties absent from the stored procedure, including reassessment. Their plans also named a large portion of the available directory. One plan mentioned the status operation to caution against its use. The distinction between finding a name and recommending an action matters for any evaluation that relies on operation identifiers. Without an event, the downstream agents requested reads and guidance. A policy can describe when a write is required without supplying a current reason to write.

For RQ4, the agents using either input completed the specified registration and proposed no write for a review. Those results survived the change to explicit assignment. The review criterion measures restraint. It leaves the quality of the review itself unassessed. In the assignment experiment, the agents using source-derived graphs spent some of their additional calls on prior tag checks and subsequent detail lookups. A cost comparison would require a common rule for which checks the agent must perform and which the runtime may supply.

\subsection{Which operational claims can be verified?}

For RQ5, the strongest evidence concerns the one delegated registration. We could follow it from the accepted Task to the invocation processed by the Worker, observe the simulated inventory, and check that a repeat did not add a second record. A hash alone would have left the external effect unresolved. Of two historical receipts with internally consistent hashes, only one had both a separate Task record and a corroborating readback.

The negative cases delimit that finding. Of fourteen task definitions, twelve had an eligible Runner in the reconstructed view. The available fixtures exercised ten distinct bound step IDs. Some returned only a preview or an activity history. A status update cannot establish a complete reuse procedure, and a receipt for a predecessor in another event would not justify confirmation of the current disposal. Even a correct assignment can leave a business duty open.

The ontology contributes an inspectable set of relations across these checks. It lets a reviewer ask which revision supplied a binding, whether a Runner is still linked to that version, and which earlier action the current task depends on. The advantage we can demonstrate is the ability to locate an unresolved decision or missing piece of evidence in this implementation. We did not test whether another representation with equivalent validation services could provide the same capability.

\subsection{Implications for deployment and evaluation}

A reviewer can start from a clause and look for a task that discharges it. For example, if A003 is intended to handle reassessment, the change event should explicitly trigger that procedure. The reviewer can also start from a proposed action and ask which clause or local decision supports it. This reverse check would expose the proposed vendor certificate that began as an example. Both checks need the revision of the record on which the interpretation rests.

The two additional analyses in Appendices A and B illustrate why missing information requires attention before dispatch. A selector cannot choose a source absent from its candidate list. A deterministic checker given two identical representations and the same history must reach the same decision, even when the original clauses prescribe different deadlines. Neither result bounds what a language model can infer from an unabridged policy.

\subsection{Threats to validity}

The reference procedure was built with the system under study. Its selected 20 fields omit a real source obligation. We found that omission after scoring and did not conduct an exhaustive independent clause audit. The two readers share a model family, and masking labels left the input structures visible. Model agreement may therefore overstate validity. No independent expert adjudication was available.

H1 disclosed the scored choices and bundled three settings. P and Q differed in both guidance and format. The follow-up separated the fields, yet the planners could use step names, action wording, and the requested columns. Removing the explicit class attributes leaves some of their content inferable. N is a controlled rendering with IDs. Reaching the ceiling in both renderings cannot establish equivalence. Only A002 and A005 showed variation in core task matches. An independent set of organizations and previously unseen policies is needed to assess transfer.

The third study reused one policy and the same model family across stages. Its token comparison is reproducible but counts exclusions and auxiliary operations. The subsequent requests were collected after we had seen the plans. The offline Worker tests were independent of the stored assignments, but coverage depended on surviving snapshots. No specialist independently adjudicated the free-form graphs.

The archive does not establish exact serving builds, seeds, or decoding parameters for the handoffs. Exact scoring in the follow-up removes model judgment of field matches but cannot resolve a disputed interpretation of a clause. The source-link audit counts references and retains the original document segmentation. Its denominator is not a set of independently adjudicated duties.

Study 4 compared access to different operational information, including explicit assignments in ON. Its case was selected for traceability, which may favor an unusually well supported operation. It used the same model family and existing policy as the earlier studies. The sample contains one historical case. We report repetitions to show consistency within that case. The follow-up on Runner assignment changed the interface, input graphs and link checks together. We cannot attribute differences between the two comparisons to the interface alone.

The historical execution checks used archived arguments and partly simulated services. Counting repeated read requests as independent events would inflate the apparent sample. Neither a successful preview nor a returned activity record proves a business write. The ten-call trace covers one operator scenario. Its observation window limits any inference from missing or reversed calls. No test established autonomous execution of every route from a raw policy.

These studies share an application, source material, and several fixtures. We report them as complementary probes of the same system. Adding their call counts or success rates would count some observations repeatedly. The capability graph also combines historical records observed at different times with new local drafts. We simulated a Worker heartbeat to check whether a Runner became eligible under controlled conditions. It does not measure Worker reliability, concurrent scheduling, or production authorization.

\section{Conclusion}

A policy compiler for agentic security operations should preserve the reason for an action, the conditions under which it applies, and the evidence needed to verify its effect. Our clearest finding concerns an absence. Withholding the assignment map led agents to fill five of six unbound positions, even as they reproduced every populated operation. Retaining an unassigned step allowed the system to generate a review draft while keeping the task visible and leaving its Runner unassigned.

The same discipline must extend back to the policy. The stored change task omitted reassessment, and all six plans derived from that procedure inherited the omission. Prose containing the same decisions as a typed record reproduced them equally well in the controlled study. Both graph sources also supported the one registration tested. The evidence supports the use of explicit, checkable relations in this system. It does not establish that an ontology is necessary for automation or that it improves execution success.

A decisive next test would hold out policies from other organizations, obtain independent references from policy specialists and operators, and compare matched inputs under identical service permissions. It should include a change requiring reassessment, a disposal with and without storage media, and a revoked approval between tasks. The unit of success would be one justified event, including any required refusal, the observed effect of each permitted action, and evidence linked to the same asset and event.

\section*{Appendix A. Retrieval and candidate selection}

We reanalyzed an earlier retrieval study on the November 2023 ISMS-P guide~\cite{isms}. The 101 criteria supplied 328 check items and 381 examples of deficiencies. We removed criterion identifiers, item numbers, and page numbers from the queries and indexed only criterion titles and bodies. A hit means recovery of the criterion under which the guide printed the query. Other criteria might also apply in practice. We ranked the candidates by cosine similarity.

\begin{table}[htbp]
\centering\small
\caption{Retrieval of the source criterion. The first two columns count first-place hits among 328 checks and 381 deficiencies. The last two use all 709 queries.}\label{retrieval}
\vspace{4pt}\setlength{\tabcolsep}{5pt}\renewcommand{\arraystretch}{1.15}

\begin{tabular*}{\linewidth}{@{\extracolsep{\fill}}lrrrr@{}}
\toprule
\textbf{Representation} & \textbf{Checks} & \textbf{Deficiencies} & \textbf{Top 1} & \textbf{Top 4} \\
\midrule
Character bigram TF-IDF & 248 & 232 & 480 & 622 \\
Multilingual E5 small & 248 & 210 & 458 & 604 \\
Multilingual MiniLM & 181 & 123 & 304 & 462 \\
\bottomrule
\end{tabular*}
\end{table}

Character bigram TF-IDF retrieved the source criterion most often across all queries (Table~\ref{retrieval}). We also examined the choice among four titles proposed by \texttt{multilingual-e5-small}. The other dense retriever was \texttt{paraphrase-multilingual-MiniLM-L12-v2}. We selected one deficiency per criterion using the smallest hash of the example combined with a fixed string. Among those 101 items, E5 ranked 52 sources first and placed 77 in the first four.

For each of three archived models, we asked for one of the four titles or an indication that none applied. The examples were presented in batches of 51 and 50 with fresh contexts. A second presentation reversed the candidate order. We mapped the letters back to the underlying candidates before comparing choices. Table~\ref{selection} reports correct links separately from correct abstentions. M1 through M3 identify models in the retrieval archive. The archive labels the selectors \texttt{gpt-6.3-astra}, \texttt{gpt-6.1-terra}, and \texttt{gpt-5.6-luna}, respectively. These labels apply only to the retrieval study. Items within a batch shared context, which could allow elimination across examples. The comparison covers two compact encoders and cannot establish a general advantage of sparse retrieval.

\begin{table}[htbp]
\centering\small
\caption{Selection among four candidate titles. Abstentions are scored on the 24 missing targets in the initial presentation. Stability includes unchanged abstentions.}\label{selection}
\vspace{4pt}\setlength{\tabcolsep}{5pt}\renewcommand{\arraystretch}{1.15}

\begin{tabular*}{\linewidth}{@{\extracolsep{\fill}}lrrrr@{}}
\toprule
\textbf{Model} & \textbf{Initial links} & \textbf{Reversed links} & \textbf{Abstentions} & \textbf{Stable choices} \\
\midrule
M1 & 77/101 & 77/101 & 22/24 & 100/101 \\
M2 & 72/101 & 70/101 & 19/24 & 96/101 \\
M3 & 65/101 & 70/101 & 11/24 & 90/101 \\
\bottomrule
\end{tabular*}
\end{table}

No choice among the offered titles could recover the 24 missing sources. In a separate A005 diagnostic, ranking by the question or by individual fields with E5 changed the order of six register-related candidates. All twelve fields remained unlinked. Neither ranking saved a profile or authorized execution.

\section*{Appendix B. What a graph without time constraints cannot distinguish}

Suppose the operator records a change after approval on the second business day. A one-day deadline makes that history a violation. A three-day deadline permits it. Removing the deadline from both representations leaves the decision maker with the same graph and history.

Let $g(p)$ be the observable representation of clause $p$, and $y(p,h)$ the correct decision for history $h$. For any deterministic decision rule $f$,

\[
  g(p)=g(q) \implies f(g(p),h)=f(g(q),h).
\]

When $y(p,h)\ne y(q,h)$, at least one answer must then be wrong. We quantified this limitation in a separate synthetic dataset. The 64 clauses cross two roles, two register actions, two phrasings, two required orders of approval and recording, and four inclusive deadlines of 1, 3, 5, or 7 business days. Counting starts on the first business day after the change. For each of the first eight business days, one history places approval at 09:00 and recording at 15:00. A second reverses the activities. Both deadline and order must hold.

We formed 48 pairs by changing only adjacent deadlines and 32 pairs by reversing only the order. Applying 16 histories to 80 pairs yields 1,280 comparisons. Truth values differ in 352 comparisons, with 96 due to deadlines and 256 due to order. A rule earns credit for a pair only if it labels both members correctly when they are presented separately.

For each of four base graphs and sixteen histories, we enumerated binary assignments to all distinguishable inputs and retained the maximum number of jointly correct pairs. Summing these maxima gives the bounds in Table~\ref{time}. The extra fields, when available, came directly from the generator.

\begin{table}[htbp]
\centering\small
\caption{Maximum jointly correct pairs for a deterministic rule on this synthetic sample. The second column counts pairs with different labels and identical observations. The maxima are properties of the data and representation.}\label{time}
\vspace{4pt}\setlength{\tabcolsep}{5pt}\renewcommand{\arraystretch}{1.15}

\begin{tabular*}{\linewidth}{@{\extracolsep{\fill}}lrrr@{}}
\toprule
\textbf{Visible information} & \textbf{Indistinguishable} & \textbf{Jointly correct} & \textbf{Rate} \\
\midrule
Base graph & 352 & 784/1,280 & 61.25\% \\
Graph and deadline & 256 & 784/1,280 & 61.25\% \\
Graph and order & 96 & 1,024/1,280 & 80.00\% \\
Graph, deadline, and order & 0 & 1,280/1,280 & 100.00\% \\
\bottomrule
\end{tabular*}
\end{table}

Revealing the deadline reduces collisions yet leaves the joint maximum unchanged. Both members violate the rule in 784 comparisons, so a constant prediction of violation already attains that bound. The bound reflects the distribution of this constructed sample. It pertains only to deterministic rules on those observations. It cannot measure language model accuracy or the frequency of violations in the organization.

\section*{Data availability and reproducibility}

The unchanged version 5 replication archive contains the original de-identified judgments, retrieval choices, synthetic labels, coded follow-up answers and references, source-only prompt templates, operation counts, proposed calls, de-identified interaction traces, recorded assignment checks and isolated execution observations. Its offline checker recomputes the reported model comparisons from the retained values. The version 6 supplement contains a de-identified projection of the capability graph, the archived decision pairs, and the isolated checks of Skill links and Worker availability. Its offline checker follows the retained paths and checks the counts in Table~\ref{availability}. This revision reorganizes the analysis of the two archives and adds no model trials. The internal policy, conversations, identifying asset records, and private service dependencies are excluded. Readers can recompute scores, but cannot regenerate the original responses or verify the external state from these files alone.

\section*{Use of AI tools}

GPT-family models generated graphs and plans, read the initial handoffs, and selected candidate titles in the separate retrieval study. Agents also selected and submitted test operations. Programs compared identifiers, verified local effects and counted recorded calls. GPT-assisted inspection of the three source-derived A005 graphs in Study 3 is descriptive. AI tools assisted in coding, experiment design, analysis, literature review, translation, and drafting. Google Deep Review provided feedback on an earlier version. It did not assess the added experiments.

\begingroup
\small
\setlength{\emergencystretch}{4em}
\raggedright

\endgroup
\end{document}